\documentclass[letter]{aa}  

\usepackage{graphicx}
\usepackage{txfonts}
\usepackage{booktabs}
\usepackage{placeins}
\usepackage[]{hyperref}
\begin{document}

\title{Cepheid Metallicity in the Leavitt Law (C--MetaLL) survey}
\subtitle{XI. Metallicity dependence of period-Wesenheit relations based on $Gaia$ DR4 parallaxes.} 

   \author{V. Ripepi\inst{1}
          \and
          G. Catanzaro\inst{2}
          \and
         G. Clementini \inst{3}
          \and 
          M. Marconi\inst{1} 
          \and
          R. Molinaro\inst{1}
        \and
        I. Musella \inst{1}
       \and
          E. Trentin\inst{1}
          \and
          F. Cusano \inst{3}
          \and
          M. Romaniello\inst{4}
         \and 
         L. Salmeri\inst{1,5}
         \and
         T. Sicignano\inst{1,6,7}
         \and
         A. Bhardwaj\inst{8}
        \and
        S. Leccia\inst{1}
        \and
        G. De Somma\inst{1,6}
          \and
         J. Storm\inst{9}
         \and
         V. Testa\inst{10}
          }

   \institute{INAF-Osservatorio Astronomico di Capodimonte, Salita Moiariello 16, 80131 Naples, Italy\\
              \email{vincenzo.ripepi@inaf.it}
\and
INAF-Osservatorio Astrofisico di Catania, Via S.Sofia 78, 95123, Catania, Italy 
\and
INAF-Osservatorio di Astrofisica e Scienza dello Spazio, Via Gobetti 93/3, I-40129 Bologna, Italy 
\and
European Southern Observatory, Karl-Schwarzschild-Strasse 2, 85748 Garching bei München, Germany 
\and
Department of Physics "Ettore Pancini", University of Naples "Federico II", Via Cinthia 21, I-80126 Naples, Italy
   \and 
Scuola Superiore Meridionale, Largo San Marcellino 10 I-80138 Napoli, Italy
\and
Istituto Nazionale di Fisica Nucleare (INFN)-Sez. di Napoli, Via Cinthia, 80126 Napoli, Italy
\and
Inter-University Center for Astronomy and Astrophysics (IUCAA), Post Bag 4, Ganeshkhind, Pune 411 007, India
\and
Leibniz-Institut f\"{u}r Astrophysik Potsdam (AIP), An der Sternwarte 16, D-14482 Potsdam, Germany
\and 
INAF – Osservatorio Astronomico di Roma, via Frascati 33, I-00078 Monte Porzio Catone, Italy
             }

   \date{Received September 15, 1996; accepted March 16, 1997}

 
  \abstract{
The C-MetaLL project has provided homogeneous spectroscopic abundances for 337 Classical Cepheids (DCEPs), for which we also compiled intensity-averaged magnitudes across multiple optical and near-infrared (NIR) bands, periods, pulsation modes, and \textit{Gaia} Data Release 4 (DR4) parallaxes corrected for individual zero-point (ZP) biases, yielding a final working sample of 326 stars after astrometric quality cuts. We computed optical and NIR Wesenheit magnitudes using both the Cardelli et al. and Fitzpatrick reddening laws, and converted Johnson--Cousins Wesenheit magnitudes into their \textit{Hubble} Space Telescope (HST) equivalents using empirical relations. We applied a robust photometric parallax technique that simultaneously fits all parameters -- including the global ZP counter-correction to \textit{Gaia} parallaxes -- and handles outliers via a Cauchy likelihood to account for the sample's excess variance. We find a milder metallicity dependence ($\gamma= -0.382 \pm 0.059$\,mag\,dex$^{-1}$ for the HST-like WcHVI index) than in our previous measurements using \textit{Gaia} DR3, bringing our results into closer agreement with recent literature reports. We find no significant metallicity dependence in the slopes of the Period--Wesenheit--metallicity (PWZ) relations. Adopting an $\mathcal{N}(0, 3)\,\mu$as prior, the \textit{Gaia} parallax ZP counter-correction ($\epsilon$) drops to a few $\mu$as and is constrained to $\sim 2\,\mu$as. Applying our PWZ relations to $\sim$4500 Large Magellanic Cloud (LMC) DCEPs yields distances within $1\sigma$ of geometric estimates for all indices except WVI\_C89, confirming a minor reddening-law impact in the NIR. 
In a combined three-anchor calibration relative to SH0ES ($H_0 = 73.04 \pm 1.04$\,km\,s$^{-1}$\,Mpc$^{-1}$), our revised WcHVI metallicity term shifts $H_0$ by $-0.53\%$ ($-0.39$\,km\,s$^{-1}$\,Mpc$^{-1}$, to $72.65$\,km\,s$^{-1}$\,Mpc$^{-1}$), while the $\epsilon$ uncertainty contributes $\pm 0.20\%$ ($\pm 0.14$\,km\,s$^{-1}$\,Mpc$^{-1}$). Although neither effect can resolve the Hubble tension, the metallicity shift alone corresponds to nearly 40\% of the current SH0ES $1\sigma$ uncertainty.

  }

   \maketitle

%

\section{Introduction}

Classical Cepheids (DCEPs) are fundamental standard candles to derive distances on a wide range of scales, up to a few tens of Mpc, thanks to their Period-Luminosity (PL) relation \citep{Leavitt1912}. This occurrence allows calibrating the cosmic distance scale to estimate the local value of the Hubble constant, $H_0$ \citep[e.g.,][]{Riess2016, Riess2022a}. Recently, \citet{H0DN2026} measured $H_0 = 73.50 \pm 0.81 \, \mathrm{km \, s^{-1} \, Mpc^{-1}}$. However, this value remains discrepant by $5-7\sigma$ from early Universe measurements based on the Cosmic Microwave Background \citep[CMB, e.g.,][]{Planck2020, Verde2024} and BBN+BAO (Big Bang Nucleosynthesis plus Baryon Acoustic Oscillations) within a flat $\Lambda$CDM (Cold Dark Matter) model \citep{Abdul2025}.

While the origin of this ``Hubble tension'' is heavily debated, most systematic errors in the distance ladder have been firmly ruled out \citep{Riess2022a, H0DN2026}. Nevertheless, the exact metallicity dependence of the PL relations and their reddening-free counterparts, the Period-Wesenheit \citep[PW;][]{Madore1982} relations, still requires clarification. Although the modern cosmic distance ladder is largely insensitive to variations in the metallicity parameter $\gamma$ \citep[mag dex$^{-1}$, e.g.][]{Riess2022a}, defining its precise value is essential to accurately quantify the $H_0$ discrepancy and constrain stellar pulsation models.

Historically, direct empirical calibrations were hindered by a narrow, near-solar metallicity baseline for Milky Way (MW) DCEPs \citep{Groenewegen2018, Riess2021}. Even with $Gaia$ DR3 \citep{GaiaVallenari}, this restricted [Fe/H] range remained a bottleneck \citep{Trentin2024b}. To address this limitation, we launched the C-MetaLL project, obtaining high-resolution spectroscopy for hundreds of Galactic DCEPs to push empirical boundaries into the metal-poor regime ([Fe/H] $< -0.4$ dex). Leveraging this extended baseline, our previous analyses revealed a strong metallicity effect: $\gamma \sim -0.3$ to $-0.5$ mag dex$^{-1}$ \citep{Trentin2024b, Ripepi2026}, corroborated by \citet{Wang2025}.

In contrast, the SH0ES team \citep{Riess2022a} and \citet{Breuval2024}, relying also on Magellanic Cloud (MC) samples, reported a milder dependence ($\sim -0.2$ mag dex$^{-1}$), while \citet{Madore2025a} argued for a null dependence \citep[but see counter-arguments in][]{Breuval2025}. As highlighted by \citet{Bhardwaj2024}, these conflicting $\gamma$ values likely stem from the poorer precision of earlier parallaxes for metal-poor MW DCEPs, or the distinct methodologies of using MW-only abundances versus mixed MW-MC samples.

To help resolve this ongoing debate, this letter presents a significant advancement over our 2026 framework by anchoring the analysis on the newly released $Gaia$ DR4 parallaxes and expanding our chemically homogeneous C-MetaLL dataset to 337 DCEPs.

\section{Observational data used in this work.} 

The observational data used in this work consist of a sample of 337 DCEPs whose homogeneous chemical abundances have been published by \citet{Trentin2026}. The photometry for these objects has been taken from \citet{Ripepi2026} for 290 objects, while for the remaining 47, the $V,I,J,H,K_s$ magnitudes have been calculated exactly as in that paper (see their sect. 2.1). 

In the following we will use the Wesenheit magnitudes calculated for $R_V=3.1$, consistently with our previous works, and considering that a different $R_V$ value would only impact the optical Wesenheit using $V,I$, because the NIR ones are almost insensitive to $R_V$ \citep[e.g.][]{Skowron2026}. As in \citet{Ripepi2026}, we adopt both \citet{Cardelli1989} and \citet{Fitzpatrick1999} reddening laws in calculating the Wesenheit magnitudes. The Wesenheit magnitudes used in this paper are listed in Table~\ref{tab:wesenheit_coeffs} and their origin is described in the notes to the table. 
For the astrometry, we adopt parallaxes from $Gaia$ DR4, which we discuss in detail in Sect.~\ref{sect:analysisOfParallaxes}.
Finally, the photometric, astrometric and spectroscopic data used in this paper are listed in Table~\ref{tab:data}. 

\begin{figure}
   \includegraphics[width=8cm]{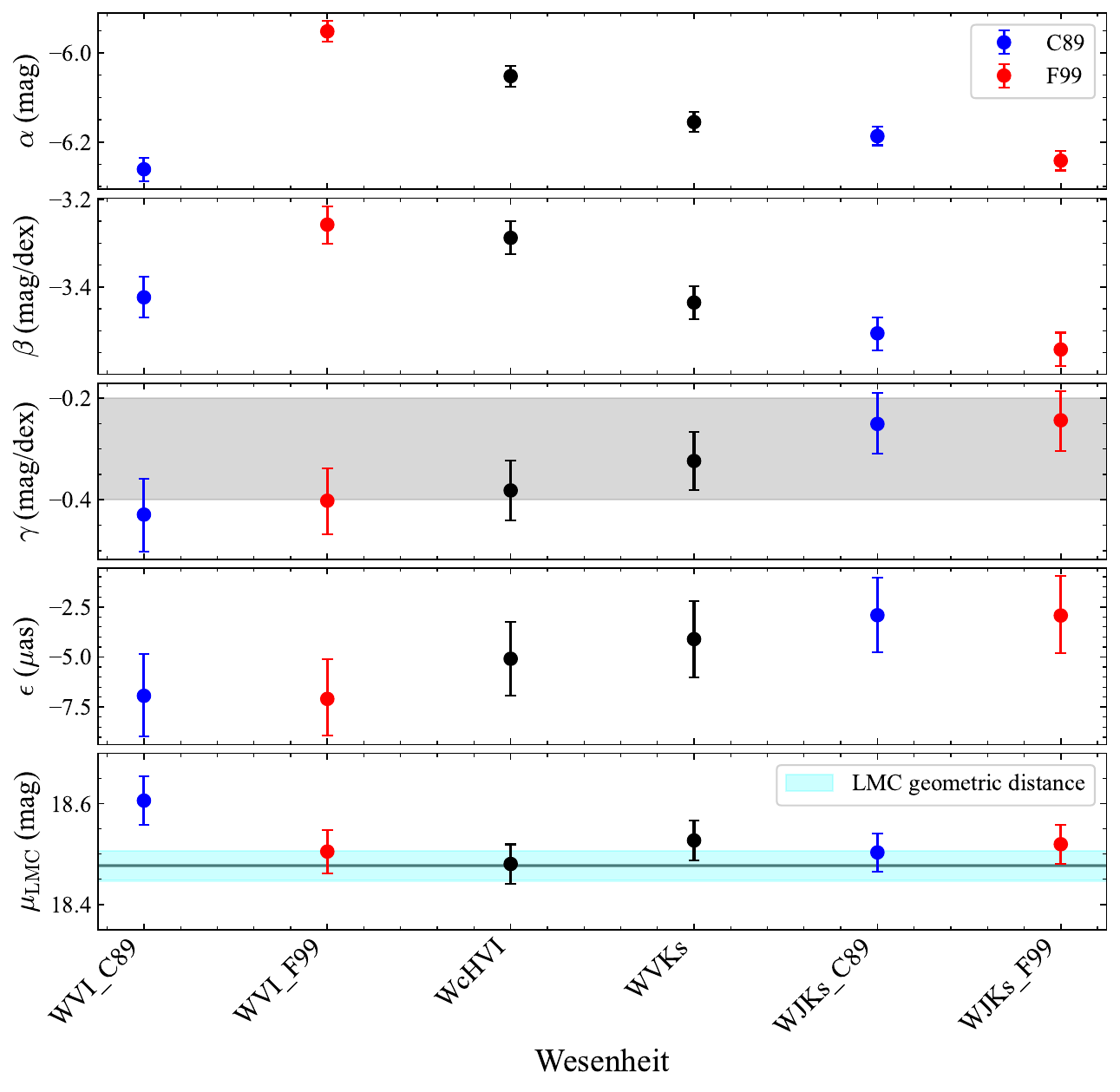}
   \caption{Values of the parameters $\alpha,\,\beta,\,\gamma$, and $\epsilon$, for the different Wesenheit magnitudes considered in this work. Blue and red filled circles show the results obtained by adopting the \citet{Cardelli1989} and \citet{Fitzpatrick1999} reddening laws (C89 and F99 in the label), respectively. Black filled circles show Wesenheit magnitudes without a distinction between the two reddening laws. The shaded area comprises the range $-0.4<\gamma<-0.2$ mag dex$^{-1}$, where most of the recent literature results are located \citep[see][]{Ripepi2026}. The fifth panel show the LMC distance moduli calculated from our baseline PWZ relations. The shaded region corresponds to the geometric distance of the LMC by \citet{Pietrzynski2019} $\pm 1 \sigma$.
   }
              \label{fig:coefficientsBaseline}
   \end{figure}

\begin{table*}
\centering
\tiny\setlength{\tabcolsep}{3pt}
\caption{Period-Wesenheit-metallicity relations.}
\label{tab:results}
\begin{tabular}{lccccccccccc}
\hline\hline
Band/Wesenheit & $N_{in}$ & $\alpha$ (mag) & $\beta$ (mag dex$^{-1}$) & $\gamma$ (mag dex$^{-1}$) & $\epsilon$ ($\mu$as) & $\sigma_{int}$ (mag) & $\mu_{LMC}$ (mag) & AIC & BIC & $\chi^2_\nu$ \\
\hline
\multicolumn{11}{c}{\textit{PWZ Relations without $\delta$ term}} \\
\hline
WVI\_C89 & 313 & $-6.261^{+0.026}_{-0.027}$ & $-3.424^{+0.047}_{-0.046}$ & $-0.429^{+0.070}_{-0.072}$ & $-6.9^{+2.1}_{-2.0}$ & $0.178^{+0.014}_{-0.013}$ & $18.606^{+0.048}_{-0.048}$ & $-1942.1$ & $-1923.3$ & $1.40$ \\
WVI\_F99 & 309 & $-5.952^{+0.023}_{-0.023}$ & $-3.258^{+0.042}_{-0.043}$ & $-0.402^{+0.064}_{-0.065}$ & $-7.1^{+2.0}_{-1.8}$ & $0.139^{+0.014}_{-0.014}$ & $18.505^{+0.043}_{-0.043}$ & $-2012.9$ & $-1994.1$ & $1.36$ \\
WcHVI & 318 & $-6.052^{+0.022}_{-0.023}$ & $-3.288^{+0.037}_{-0.037}$ & $-0.382^{+0.059}_{-0.058}$ & $-5.1^{+1.8}_{-1.9}$ & $0.157^{+0.012}_{-0.012}$ & $18.480^{+0.039}_{-0.039}$ & $-2095.1$ & $-2076.3$ & $1.38$ \\
WVKs & 317 & $-6.155^{+0.022}_{-0.022}$ & $-3.436^{+0.037}_{-0.039}$ & $-0.324^{+0.058}_{-0.057}$ & $-4.1^{+1.9}_{-1.9}$ & $0.160^{+0.012}_{-0.011}$ & $18.527^{+0.039}_{-0.039}$ & $-2101.6$ & $-2082.8$ & $1.30$ \\
WJKs\_C89 & 317 & $-6.187^{+0.022}_{-0.020}$ & $-3.506^{+0.037}_{-0.038}$ & $-0.251^{+0.061}_{-0.058}$ & $-2.9^{+1.9}_{-1.9}$ & $0.151^{+0.011}_{-0.011}$ & $18.503^{+0.038}_{-0.038}$ & $-2116.3$ & $-2097.5$ & $1.37$ \\
WJKs\_F99 & 317 & $-6.242^{+0.022}_{-0.022}$ & $-3.543^{+0.039}_{-0.039}$ & $-0.244^{+0.057}_{-0.061}$ & $-2.9^{+2.0}_{-1.9}$ & $0.158^{+0.012}_{-0.011}$ & $18.520^{+0.039}_{-0.039}$ & $-2101.5$ & $-2082.7$ & $1.37$ \\
\hline
\end{tabular}

\begin{tabular}{lccccccccccc}
\multicolumn{12}{c}{\textit{PWZ Relations with $\delta$ term}} \\
\hline
Band/Wesenheit & $N_{in}$ & $\alpha$ (mag) & $\beta$ (mag dex$^{-1}$) & $\gamma$ (mag dex$^{-1}$) & $\delta$ (mag $dex^{-2}$) & $\epsilon$ ($\mu$as) & $\sigma_{int}$ (mag) & $\mu_{LMC}$ (mag) & AIC & BIC & $\chi^2_\nu$ \\
\hline
WVI\_C89 & 313 & $-6.260^{+0.026}_{-0.027}$ & $-3.452^{+0.055}_{-0.051}$ & $-0.494^{+0.099}_{-0.095}$ & $-0.176^{+0.181}_{-0.175}$ & $-6.7^{+2.0}_{-2.0}$ & $0.176^{+0.015}_{-0.015}$ & $18.601^{+0.068}_{-0.068}$ & $-1940.5$ & $-1917.9$ & $1.39$ \\
WVI\_F99 & 310 & $-5.953^{+0.023}_{-0.023}$ & $-3.275^{+0.049}_{-0.050}$ & $-0.446^{+0.087}_{-0.081}$ & $-0.108^{+0.159}_{-0.156}$ & $-6.9^{+2.0}_{-1.9}$ & $0.137^{+0.015}_{-0.014}$ & $18.502^{+0.060}_{-0.060}$ & $-2011.1$ & $-1988.5$ & $1.41$ \\
WcHVI & 318 & $-6.053^{+0.021}_{-0.022}$ & $-3.293^{+0.044}_{-0.043}$ & $-0.389^{+0.072}_{-0.072}$ & $-0.040^{+0.140}_{-0.143}$ & $-5.2^{+1.9}_{-1.8}$ & $0.156^{+0.012}_{-0.012}$ & $18.483^{+0.051}_{-0.051}$ & $-2093.3$ & $-2070.7$ & $1.39$ \\
WVKs & 317 & $-6.155^{+0.022}_{-0.021}$ & $-3.434^{+0.041}_{-0.040}$ & $-0.314^{+0.077}_{-0.079}$ & $0.027^{+0.148}_{-0.142}$ & $-4.0^{+1.9}_{-1.8}$ & $0.160^{+0.012}_{-0.011}$ & $18.526^{+0.054}_{-0.054}$ & $-2099.5$ & $-2077.0$ & $1.31$ \\
WJKs\_C89 & 317 & $-6.187^{+0.021}_{-0.022}$ & $-3.493^{+0.040}_{-0.042}$ & $-0.218^{+0.081}_{-0.082}$ & $0.093^{+0.156}_{-0.155}$ & $-2.9^{+1.9}_{-2.0}$ & $0.151^{+0.011}_{-0.011}$ & $18.504^{+0.056}_{-0.056}$ & $-2114.7$ & $-2092.1$ & $1.37$ \\
WJKs\_F99 & 317 & $-6.242^{+0.022}_{-0.022}$ & $-3.531^{+0.043}_{-0.043}$ & $-0.216^{+0.082}_{-0.078}$ & $0.087^{+0.156}_{-0.156}$ & $-3.0^{+2.0}_{-1.9}$ & $0.158^{+0.012}_{-0.012}$ & $18.519^{+0.056}_{-0.056}$ & $-2099.9$ & $-2077.3$ & $1.37$ \\
\hline
\end{tabular}
\tablefoot{The coefficients $\alpha, \beta, \gamma, \delta$ correspond to the zero-point, slope, metallicity term of the zero point and of the slope, respectively. $\epsilon$ is the \textit{Gaia} parallax zero-point counter-correction, and $\sigma_{int}$ is the fitted intrinsic dispersion. The $\mu_{LMC}$ is estimated utilising about 4500 DCEPs in the LMC. $N_{in}$ represents the number of inliers used in computing the reduced chi-squared $\chi^2_\nu$. AIC and BIC are the Akaike and Bayesian Information Criteria.}
\end{table*}

\section{Algorithm and Fitting Procedure}
\label{sec:algorithm}

To derive the updated period-Wesenheit-metallicity (PWZ) relations, we adopted an advanced Bayesian framework. While the fundamental architecture of the photometric parallax method relies on the formulation detailed in our previous work \citep[see eq. 4 in][also including the global parallax counter-correction term $\epsilon$]{Ripepi2026}, the present approach introduces several important improvements. Primarily, we shifted from adopting a fixed theoretical intrinsic dispersion for the Wesenheit magnitudes to treating it as a free parameter ($\sigma_{int}$). Moreover, we implemented a rigorous propagation of individual metallicity uncertainties into the total error budget and introduced a framework to formally test the metallicity dependence on the period-luminosity slope \citep[already investigated in previous papers][]{Ripepi2019, Ripepi2021a, Trentin2024b}.

Let $W$ represent the generic absolute magnitude or Wesenheit index. The modelled absolute magnitude is defined as:
\begin{equation}
    W_{phot} = \alpha + (\beta + \delta \mathrm{[Fe/H]})(\log P - 1.0) + \gamma \mathrm{[Fe/H]}
    \label{eq:w_definition}
\end{equation}
where $\alpha$, $\beta$, and $\gamma$ are the zero-point, standard slope, and zero-point metallicity coefficients, respectively. The cross-term, $\delta$, allows the slope of the relation to vary as a function of metallicity. To formally evaluate whether this added complexity is physically justified by the data, our pipeline fits both a standard 5-parameter model ($\alpha$, $\beta$, $\gamma$, $\epsilon$, and $\sigma_{int}$, with $\delta \equiv 0$) and the extended 6-parameter model (i.e. adding $\delta$) for every band, allowing for rigorous statistical comparison. 
To ensure strict physical consistency when computing the apparent Wesenheit indices ($w$) and comparing the Galactic sample to the LMC, our framework allows for the adoption of distinct extinction laws---specifically \citet{Cardelli1989} or \citet{Fitzpatrick1999}. 
The predicted photometric parallax (in mas) is given by:
   $ \varpi_{phot} = 10^{-0.2(w - W_{phot} - 10)}.$
The inference relies on minimizing the $\chi^2$ statistic comparing $\varpi_{phot}$ with the observed Gaia parallax $\varpi_{DR4}$, corrected by a global zero-point counter-correction $\epsilon$ \citep[e.g.][and references therein]{Groenewegen2018,Riess2021,Ripepi2026}:

$    \chi^2 = \sum_{i=1}^{N} \left( \frac{\varpi_{DR4, i} - \varpi_{phot, i} + \epsilon}{\sigma_{tot, i}} \right)^2,$
where $N$ is the number of DCEPs in the sample.
A further improvement in our current methodology is the fully dynamic treatment of the total error budget, $\sigma_{tot, i}$, which is the quadrature sum of the astrometric uncertainty and the photometric parallax uncertainty:
 $   \sigma_{tot, i}^2 = \sigma_{\varpi, i}^2 + \sigma_{\varpi_{phot}, i}^2$.
Through standard error propagation, the uncertainty on the photometric parallax is $\sigma_{\varpi_{phot}, i} \approx 0.46 \times \varpi_{phot, i} \times \sigma_{\mu, i}$, where the distance modulus uncertainty $\sigma_{\mu, i}$ combines the observational photometric error ($\sigma_w$), the fitted intrinsic model width ($\sigma_{int}$), and the propagated metallicity error:
 $   \sigma_{\mu, i}^2 = \sigma_{w, i}^2 + \sigma_{int}^2 + \left[ \left(\gamma + \delta(\log P_i - 1.0)\right) \times \sigma_{\mathrm{[Fe/H]}, i} \right]^2$.
Unlike previous approaches that adopted a fixed representative coefficient to stabilise the variance, our current framework dynamically evaluates the exact analytical derivative of the model with respect to metallicity ($\frac{\partial W}{\partial \mathrm{[Fe/H]}}$) at every integration step, ensuring fully self-consistent error propagation.

To handle the presence of outlier measurements without arbitrarily clipping the dataset, we utilised a robust Cauchy loss function:
$    \mathcal{L}_{Cauchy} = \frac{c^2}{2} \sum_{i} \ln\left(1 + \left(\frac{r_i}{c}\right)^2\right)$, where $r_i = \frac{\varpi_{DR4, i} - \varpi_{phot, i} + \epsilon}{\sigma_{tot, i}}$.
The scale parameter $c$ was determined dynamically for each band based on the Median Absolute Deviation (MAD) of the residuals from an initial bounded Maximum Likelihood Estimate (MLE), scaled to ensure consistency with a normal distribution ($c = \max(1.4826 \times \mathrm{MAD} \times 4.0, 10^{-3})$).

We sampled the posterior distribution of the six-dimensional parameter space $\boldsymbol{\theta} = (\alpha, \beta, \gamma, \delta, \epsilon, \sigma_{int})$ using the affine-invariant Markov Chain Monte Carlo (MCMC) ensemble sampler \texttt{emcee} \citep{Foreman-Mackey2013}. The log-posterior is given by:
\begin{equation}
    \ln \mathcal{P}(\boldsymbol{\theta}) \propto -0.5 \left( 2\mathcal{L}_{Cauchy} + \sum_i \ln(\sigma_{tot, i}^2) \right) + \ln \mathcal{P}_{prior}(\boldsymbol{\theta})
\end{equation}

To break the well-known mathematical degeneracies inherent in photometric parallax modelling---specifically between the parallax offset $\epsilon$, the zero-point $\alpha$, and the metallicity term $\gamma$---we rigorously explored different physically motivated Gaussian priors. To impartially determine the optimal prior, as well as to adjudge whether the inclusion of the $\delta$ cross-term is warranted, we evaluated the relative goodness of the fit for all the models using the Akaike Information Criterion (AIC) and the Bayesian Information Criterion (BIC). The lowest (most favourable) information criteria were consistently achieved using a prior centred on zero with a width of $3\,\mu$as, namely $\epsilon \sim \mathcal{N}(0, 3)\,\mu$as, which we adopted as our baseline. Furthermore, because the un-normalised nature of the Cauchy loss can allow an unconstrained optimiser to artificially inflate the intrinsic dispersion to minimise residuals, we applied a Gaussian prior on $\sigma_{int} \sim \mathcal{N}(0.08, 0.05)$\,mag\footnote{These values encompass the typical dispersion of DCEP PW relations of interest in this work\citep[e.g.][]{Sos2017,Ripepi2022b}}. This mathematically penalises unphysical inflation while allowing the data to dictate the exact value within realistic boundaries.

Finally, we evaluated the absolute goodness of fit using a standard reduced chi-square ($\chi^2_\nu$) metric, computed strictly on the inlier population ($(r_i/c)^2 \le 1.5$, corresponding to a $\sim 5\sigma$ threshold for $c \approx 4\hat{\sigma}$) to prevent artificial inflation from heavy outliers. Across the various bands, we find typical values of $\chi^2_\nu \sim 1.2 - 1.4$. This represents a substantial improvement over \citet[][]{Ripepi2026}, where DR3 parallaxes and a fixed-dispersion approach were used, which yielded values closer to $\sim 2.6$. The slight residual excess variance above unity reflects a combination of the conservative nature of our Bayesian prior, the inherent non-Gaussian tails of astrometric measurements, and minor underestimations of instrumental uncertainties. 

\section{Results and discussion}

Examples of the PWZ solutions for WcHVI and WJKs\_F99 are shown in Fig.~\ref{fig:parallax_comparison}, comparing the \textit{Gaia} DR4 and photometric parallaxes (top panels) alongside the posterior distributions of $(\alpha,\,\beta,\,\gamma,\,\epsilon)$ and $\sigma_{\mathrm{int}}$ (bottom panels). The corresponding fits including the $\delta$ term are shown in Fig.~\ref{fig:parallax_comparison_withDelta}. The best-fit PWZ parameters with and without $\delta$ for our working sample of 326 Galactic DCEPs (from the 337 C-MetaLL targets) are listed in Table~\ref{tab:results} and illustrated in Figs.~\ref{fig:coefficientsBaseline} and \ref{fig:coefficientsBaseline_withDelta}. Our main results can be summarised as follows:

\begin{itemize}
    \item Both with and without the $\delta$ term, $|\alpha|$ and $|\beta|$ increase monotonically from the optical toward the near-infrared (NIR). This trend breaks only for the OGLE WVI\_C89 relation (colour coefficient $q=1.55$), which differs markedly from WVI\_F99 ($q=1.39$) in $\alpha$, $\beta$, and intrinsic dispersion ($\sigma_{\mathrm{int}}=0.178$ vs.\ $0.139$\,mag, with $\Delta\mathrm{AIC}\approx 71$). Because optical Wesenheit indices carry large colour coefficients, they are highly sensitive to the adopted extinction law; conversely, WVKs and WJKs yield virtually identical parameters under C89 and F99.

    \item Across all bands, $\delta$ is compatible with zero within $\lesssim 1\sigma$, indicating no statistically significant metallicity dependence of the PWZ slopes. This is confirmed by the AIC and BIC statistics, which increase by $\Delta\mathrm{AIC} \approx +2$ and $\Delta\mathrm{BIC} \approx +5.7$ whenever $\delta$ is included
    and explaining why $\gamma$ remains virtually unchanged between the two models.

    \item Unlike our previous \textit{Gaia} DR3 analyses, the metallicity dependence of the PWZ zero-points is milder and increases monotonically (becomes less negative) from the optical to the NIR, rising from $\approx -0.43$\,mag\,dex$^{-1}$ in WVI\_C89 to $-0.382 \pm 0.059$\,mag\,dex$^{-1}$ in WcHVI, $-0.324 \pm 0.058$\,mag\,dex$^{-1}$ in WVKs, and $\approx -0.25$\,mag\,dex$^{-1}$ in WJKs. 
    Models including $\delta$ exhibit the same trend, which may partly reflect the reduced sensitivity of NIR fluxes to metallicity-dependent atmospheric opacity and line blanketing. Importantly, for the extragalactic distance-scale index WcHVI, our value of $\gamma = -0.382 \pm 0.059$\,mag\,dex$^{-1}$ is now consistent within $1.8\sigma$ with the latest SH0ES determination \citep[$\gamma = -0.234 \pm 0.052$\,mag\,dex$^{-1}$;][]{Breuval2024}.

\item \textit{Gaia} DR4 parallaxes and individual biases show marked improvement over DR3, reducing parameter uncertainties across all bands. Consistent with our previous studies, the amplitude of the parallax zero-point counter-correction $|\epsilon|$ decreases monotonically toward longer wavelengths, from $\sim 7.0\,\mu$as in WVI\_C89 to $\sim 3.0\,\mu$as in WJKs, likely reflecting residual correlations with $\alpha$ and $\gamma$. Importantly, however, unlike in DR3, all $\epsilon$ values are mutually consistent within $1\sigma$—as physically expected, since \textit{Gaia} astrometry is independent of the chosen Wesenheit index. For WcHVI, we obtain $\epsilon = -5.1^{+1.8}_{-1.9}\,\mu$as, less than half the value found with DR3 \citep[e.g.][]{Ripepi2026}; for a typical sample parallax of $\varpi_{\mathrm{eff}} \approx 0.43$\,mas, its $\sim 1.9\,\mu$as uncertainty translates into $\pm 0.010$\,mag on the Galactic ZP (and hence on the inferred $\mu_{\mathrm{LMC}}$). As seen in the posterior contours, $\gamma$ and $\epsilon$ remain anti-correlated: shifting $\epsilon$ from $-5$ to $-8\,\mu$as in WcHVI would raise $\gamma$ to $\approx -0.30$\,mag\,dex$^{-1}$.

\item Following \citet{Ripepi2026}, we validated our calibrations against the 1\%-precise geometric distance to the LMC by \citet{Pietrzynski2019}, adopting a mean LMC metallicity of $[\mathrm{Fe/H}] = -0.41$\,dex \citep{Romaniello2022}. The resulting distance moduli $\mu_{\mathrm{LMC}}$ are listed in Table~\ref{tab:results} and shown in the bottom panel of Figs.~\ref{fig:coefficientsBaseline} and \ref{fig:coefficientsBaseline_withDelta}. Apart from the extinction-law-sensitive WVI\_C89 relation ($\mu_{\mathrm{LMC}} = 18.606 \pm 0.048$\,mag, $2.3\sigma$ higher), all relations agree within $\sim 1\sigma$ with the geometric benchmark, with WcHVI matching it almost exactly ($18.480 \pm 0.039$\,mag). Including $\delta$ leaves $\mu_{\mathrm{LMC}}$ virtually unchanged, confirming both the robustness of our calibrations and our $\mathcal{N}(0, 3)\,\mu$as prior on $\epsilon$.
\end{itemize}

Finally, following \citet{Riess2022a}, we evaluate the impact of our revised WcHVI calibration on $H_0$ relative to the SH0ES baseline \citep[$H_0 = 73.04 \pm 1.04$\,km\,s$^{-1}$\,Mpc$^{-1}$ with $\gamma = -0.234$\,mag\,dex$^{-1}$;][]{Riess2022a, Breuval2024}. Adopting the mean oxygen abundances $\langle[\mathrm{O/H}]\rangle = -0.32$\,dex for the LMC\footnote{In this range of metallicities we can safely assume that [O/H] scales as [Fe/H] \citep[see e.g. fig. 3 in][]{Trentin2026}.}, $-0.10$\,dex for NGC\,4258 \citep{Freedman2025}, $+0.03$\,dex for the MW \citep{Breuval2024}, and $-0.037$\,dex for the SN~Ia hosts \citep{Riess2022a, Freedman2025} gives differential abundances $\Delta[\mathrm{O/H}] = +0.283$, $+0.063$, and $-0.067$\,dex, respectively. Replacing $\gamma = -0.234$ with $-0.382$\,mag\,dex$^{-1}$ yields nearly equal and opposite shifts for NGC\,4258 and the MW, i.e. $-0.43\%$ ($-0.31$\,km\,s$^{-1}$\,Mpc$^{-1}$, $H_0 = 72.73$\,km\,s$^{-1}$\,Mpc$^{-1}$) and $+0.46\%$ ($+0.33$\,km\,s$^{-1}$\,Mpc$^{-1}$, $H_0 = 73.37$\,km\,s$^{-1}$\,Mpc$^{-1}$), because the SN~Ia host metallicity lies almost midway between them, whereas the metal-poor LMC anchor produces a larger shift of $-1.91\%$ ($-1.40$\,km\,s$^{-1}$\,Mpc$^{-1}$, $H_0 = 71.64$\,km\,s$^{-1}$\,Mpc$^{-1}$). In the SH0ES distance-ladder calibration, the three geometric anchors (LMC, NGC\,4258, and MW) are combined through a simultaneous global fit that accounts for the uncertainties and covariances of the anchor distances, DCEP photometry, and supernova calibration \citep{Riess2022a}. For illustrative purposes, approximating their relative contributions with inverse-variance weights of $0.32$, $0.25$, and $0.43$, respectively, yields a net metallicity shift of $-0.53\%$ ($-0.39$\,km\,s$^{-1}$\,Mpc$^{-1}$, corresponding to $H_0 = 72.65$\,km\,s$^{-1}$\,Mpc$^{-1}$, or $-0.46$\,km\,s$^{-1}$\,Mpc$^{-1}$ for equal weights). By comparison, our $\pm 1.9\,\mu$as precision on $\epsilon$ affects only the MW anchor, contributing $\pm 0.46\%$ ($\pm 0.34$\,km\,s$^{-1}$\,Mpc$^{-1}$) to a MW-only calibration—comparable to the MW metallicity shift—but only $\pm 0.20\%$ ($\pm 0.14$\,km\,s$^{-1}$\,Mpc$^{-1}$) to the combined three-anchor $H_0$, while the anti-correlation between $\epsilon$ and $\gamma$ further dampens their joint sensitivity. 
Thus, while DCEP metallicity and parallax ZP uncertainties cannot resolve the Hubble tension, the $\sim -0.4$\,km\,s$^{-1}$\,Mpc$^{-1}$ metallicity shift alone corresponds to nearly $40\%$ of the current SH0ES $1\sigma$ uncertainty ($1.4\%$), making an accurate calibration of $\gamma$ essential for sub-percent distance-scale measurements.

\begin{acknowledgements}
This work presents results from the European Space Agency (ESA) space mission {\it Gaia}. {\it Gaia} data are being processed by the {\it Gaia} Data Processing and Analysis Consortium (DPAC). Funding for the DPAC is provided by national institutions, in particular the institutions participating in the {\it Gaia} Multilateral Agreement (MLA). 
The Italian participation in DPAC has been supported by Istituto Nazionale di Astrofisica (INAF) and the Agenzia Spaziale Italiana (ASI) through grants 
I/037/08/0,  I/058/10/0,  2014-025-R.0, 2014-025-R.1.2015, 2018-24-HH.0, and grant 2025-10-HH.0 (PI M.G. Lattanzi to June 2026; PI R. Drimmel from June 2026 on) to INAF.
We acknowledge funding from INAF AF2025 GO-GTO grant "Impact of Chemical Composition on the Classical and Population II Cepheids Distance Scale" (P.I. V. Ripepi).
GDS acknowledges funding from INFN, Naples Section, through the QGSKY and Moonlight2 initiatives.
\end{acknowledgements}

\bibliographystyle{aa} 
\bibliography{myBib} 

\begin{appendix}

\FloatBarrier

\section{Analysis of the parallaxes}
\label{sect:analysisOfParallaxes}

We took the parallaxes and relative errors from the \texttt{gaia\_source} table. However, for 18 stars, the best astrometric solutions reported in the column \texttt{astrometry\_origin} do not come from the standard AGIS solution \citep[Astrometric Global Iterative Solution; ][]{Hernandez2026}, but from the different NSS (Non Single Star) tables. In particular, eight and seven objects have astrometric solutions from the \texttt{nss\_two\_body\_orbit} and \texttt{nss\_vim\_fl} tables, while one and two stars come from the \texttt{gaia\_source\_environment} and \texttt{nss\_acceleration\_astro} solutions. In all the cases, except four stars specified below, the table \texttt{gaia\_source} lists usable parallaxes and relative errors, as well as individual \texttt{tentative\_parallax\_bias} values from \citep[][]{Lindegren2026}.
For the exceptions, RW\,Cam ($Gaia$ DR4 473043922713920000) has an astrometric solution in the table \texttt{gaia\_source\_environment}, but some parameters are missing from \texttt{gaia\_source}, including the \texttt{tentative parallax bias}. In this case, we adopted the average value from Table 5 of \citet{Lindegren2026}, equal to $-0.060\pm0.010$ mas (adequate for a star with the magnitude of RW\,Cam). 
For RV\,Sco and AP\,Sgr ($Gaia$ DR4 6026412893938675712 and $Gaia$ DR4 4066429066901946368), the parallax was missing in the \texttt{gaia\_source} table. In this case, we adopted parallaxes and relative errors from the table \texttt{nss\_acceleration\_astro}, while the \texttt{tentative\_parallax\_bias} value is present in the \texttt{gaia\_source} table. 
The star ASASSN-V-J193630.51+200229.0 ($Gaia$ DR4 1825559704420479360) has a missing parallax in \texttt{gaia\_source}. In this case, we adopted the parallax and parallax error from the \texttt{nss\_two\_body\_orbit}.  

Concerning the quality of the astrometric solution, the table in \texttt{gaia\_source} does not show the standard Renormalised Unit Weight Error (RUWE) parameter for 16 stars in our dataset with solutions \texttt{gaia\_source\_environment}, \texttt{nss\_two\_body\_orbit}, and \texttt{nss\_vim\_fl}. In these cases, we replaced the conventional $\text{RUWE} < 1.4$ criterion for identifying reliable astrometry \citep[][]{Lindegren2018, Lindegren2021} with a threshold on the Astrometric Goodness of Fit in the Along-Scan direction ($\texttt{astrometric\_gof\_al}$), which is available in \texttt{gaia\_source} for all sources except RW\,Cam. 
Comparing the two parameters for all the DCEPs in our sample for which both were present revealed that $\texttt{astrometric\_gof\_al} \le 17.5$ is equivalent to the $\text{RUWE} < 1.4$ cut. Applying this threshold removed 11 astrometric outliers, reducing our final useful sample to 326 objects (including RW\,Cam).

\FloatBarrier
\section{Additional tables and figures}

\begin{table}
\caption{Adopted Wesenheit coefficients for different extinction laws.}
\label{tab:wesenheit_coeffs}
\centering
\footnotesize\setlength{\tabcolsep}{3pt}
\begin{tabular}{lcc}
\hline\hline
\noalign{\smallskip}
Coefficient & Wesenheit definition & Source \\
\noalign{\smallskip}
\hline
\noalign{\smallskip}
    WVI\_C89 & $I-1.55(V-I)$ & C89 (OGLE) \\
    WVI\_F99 & $I-1.39(V-I)$ & F99 \\
    WcHVI & $cF160W-0.386(cF555W-cF814W)$ & R16\\
    WVKs & $K_S-0.13(V-K_S)$  & C89,F99\\
    WJKs\_ C89 & $K_S-0.69(J-K_S)$ & C89\\
    WJKs\_F99 & $K_S-0.75(J-K_S)$ & F99\\
 \noalign{\smallskip}
\hline
\end{tabular}
\tablefoot{
Sources for the coefficients used to define the Wesenheit magnitudes: OGLE=\citep{Udalski1999}; F99=\citet{Fitzpatrick1999}; R16=\citet{Riess2016}; and C89=\citet{Cardelli1989}.

Note that there is only one WVKs definition because the colour coefficient is the same for both C89 and F99. 

To calculate the Wesenheit magnitude in the HST bands, we adopted the \citet{Riess2021} transformations between Johnson-Cousins $H,\,V\,,I$ and the $F160W,\,F555W,\,F814W$ bands. These magnitudes are called $cF160W,\,cF555W,\,cF814W$ to avoid confusion with the actual HST ones.}
\end{table}

\begin{table*}[htbp]
\centering
\caption{Pulsational, photometric, and astrometric data used in this work.}
\label{tab:data}
\tiny\setlength{\tabcolsep}{3pt}
\begin{tabular}{lrrrrrlrr}
\hline
  \multicolumn{1}{c}{Star} &
  \multicolumn{1}{c}{Gaia\_source\_id} &
  \multicolumn{1}{c}{RA} &
  \multicolumn{1}{c}{Dec} &
  \multicolumn{1}{c}{P} &
  \multicolumn{1}{c}{P\_fund} &
  \multicolumn{1}{c}{Mode} &
  \multicolumn{1}{c}{G} &
  \multicolumn{1}{c}{$\sigma G$} \\
  \multicolumn{1}{c}{} &
  \multicolumn{1}{c}{} &
  \multicolumn{1}{c}{(deg)} &
  \multicolumn{1}{c}{(deg)} &
  \multicolumn{1}{c}{(days)} &
  \multicolumn{1}{c}{(days)} &
  \multicolumn{1}{c}{} &
  \multicolumn{1}{c}{(mag)} &
  \multicolumn{1}{c}{(mag)} \\
  \multicolumn{1}{c}{(1)} & \multicolumn{1}{c}{(2)} & \multicolumn{1}{c}{(3)} & \multicolumn{1}{c}{(4)} & \multicolumn{1}{c}{(5)} & \multicolumn{1}{c}{(6)} & \multicolumn{1}{c}{(7)} & \multicolumn{1}{c}{(8)} & \multicolumn{1}{c}{(9)} \\
\hline
  2MASS-J05580941+2802335 & 3431275314380598272 & 89.53917 & 28.04264 & 1.79293 & 2.59465 & 1O & 12.449 & 0.000\\
  AA\_Gem & 3430067092837622272 & 91.64561 & 26.32922 & 11.31285 & 11.31285 & F & 9.386 & 0.004\\
  AD\_Pup & 5614312705966204288 & 117.01604 & -25.57777 & 13.59738 & 13.59738 & F & 9.544 & 0.001\\
  AP\_Sgr & 4066429066901946368 & 273.26040 & -23.11729 & 5.05808 & 5.05808 & F & 6.745 & 0.003\\
  AQ\_Pup & 5597379741549105280 & 119.59202 & -29.13008 & 30.15959 & 30.15959 & F & 8.158 & 0.003\\
\hline\end{tabular}\\[3ex]
\begin{tabular}{rrrrrrrrrrrrrr}
\hline
  \multicolumn{1}{c}{BP} &
  \multicolumn{1}{c}{$\sigma BP$} &
  \multicolumn{1}{c}{RP} &
  \multicolumn{1}{c}{$\sigma RP$} &
  \multicolumn{1}{c}{V} &
  \multicolumn{1}{c}{$\sigma V$} &
  \multicolumn{1}{c}{I} &
  \multicolumn{1}{c}{$\sigma I$} &
  \multicolumn{1}{c}{J} &
  \multicolumn{1}{c}{$\sigma J$} &
  \multicolumn{1}{c}{H} &
  \multicolumn{1}{c}{$\sigma H$} &
  \multicolumn{1}{c}{Ks} &
  \multicolumn{1}{c}{$\sigma Ks$} \\
  \multicolumn{1}{c}{(mag)} & \multicolumn{1}{c}{(mag)} & \multicolumn{1}{c}{(mag)} & \multicolumn{1}{c}{(mag)} & \multicolumn{1}{c}{(mag)} & \multicolumn{1}{c}{(mag)} & \multicolumn{1}{c}{(mag)} & \multicolumn{1}{c}{(mag)} & \multicolumn{1}{c}{(mag)} & \multicolumn{1}{c}{(mag)} & \multicolumn{1}{c}{(mag)} & \multicolumn{1}{c}{(mag)} & \multicolumn{1}{c}{(mag)} & \multicolumn{1}{c}{(mag)} \\
  \multicolumn{1}{c}{(10)} & \multicolumn{1}{c}{(11)} & \multicolumn{1}{c}{(12)} & \multicolumn{1}{c}{(13)} & \multicolumn{1}{c}{(14)} & \multicolumn{1}{c}{(15)} & \multicolumn{1}{c}{(16)} & \multicolumn{1}{c}{(17)} & \multicolumn{1}{c}{(18)} & \multicolumn{1}{c}{(19)} & \multicolumn{1}{c}{(20)} & \multicolumn{1}{c}{(21)} & \multicolumn{1}{c}{(22)} & \multicolumn{1}{c}{(23)} \\
\hline
  12.963 & 0.001 & 11.738 & 0.000 & 12.754 & 0.030 & 11.653 & 0.030 & 10.935 & 0.028 & 10.516 & 0.027 & 10.353 & 0.026\\
  9.973 & 0.004 & 8.632 & 0.003 & 9.747 & 0.030 & 8.534 & 0.030 & 7.647 & 0.010 & 7.191 & 0.010 & 7.086 & 0.010\\
  10.127 & 0.001 & 8.791 & 0.001 & 9.902 & 0.030 & 8.694 & 0.030 & 7.723 & 0.030 & 7.341 & 0.030 & 7.144 & 0.030\\
  7.181 & 0.015 & 6.083 & 0.015 & 6.998 & 0.030 & 6.016 & 0.030 & 5.346 & 0.010 & 4.966 & 0.010 & 4.878 & 0.010\\
  8.953 & 0.003 & 7.253 & 0.004 & 8.724 & 0.030 & 7.145 & 0.030 & 6.139 & 0.012 & 5.522 & 0.011 & 5.336 & 0.011\\
\hline\end{tabular}\\[3ex]
\begin{tabular}{rrrrrrrrrlll}
\hline
  \multicolumn{1}{c}{[Fe/H]} &
  \multicolumn{1}{c}{$\sigma$[Fe/H]} &
  \multicolumn{1}{c}{[$\alpha$/Fe]} &
  \multicolumn{1}{c}{$\sigma$[$\alpha$/Fe]} &
  \multicolumn{1}{c}{$\varpi$} &
  \multicolumn{1}{c}{$\sigma\varpi$} &
  \multicolumn{1}{c}{$\Delta\varpi_{bias}$} &
  \multicolumn{1}{c}{gof} &
  \multicolumn{1}{c}{ruwe} &
  \multicolumn{1}{c}{flag\_source} &
  \multicolumn{1}{c}{flag\_opt\_nir} &
  \multicolumn{1}{c}{astro\_orig} \\
  \multicolumn{1}{c}{(dex)} & \multicolumn{1}{c}{(dex)} & \multicolumn{1}{c}{(dex)} & \multicolumn{1}{c}{(dex)} & \multicolumn{1}{c}{(mas)} & \multicolumn{1}{c}{(mas)} & \multicolumn{1}{c}{(mas)} & \multicolumn{1}{c}{} & \multicolumn{1}{c}{} & \multicolumn{1}{c}{} & \multicolumn{1}{c}{} & \multicolumn{1}{c}{} \\
  \multicolumn{1}{c}{(24)} & \multicolumn{1}{c}{(25)} & \multicolumn{1}{c}{(26)} & \multicolumn{1}{c}{(27)} & \multicolumn{1}{c}{(28)} & \multicolumn{1}{c}{(29)} & \multicolumn{1}{c}{(30)} & \multicolumn{1}{c}{(31)} & \multicolumn{1}{c}{(32)} & \multicolumn{1}{c}{(33)} & \multicolumn{1}{c}{(34)} & \multicolumn{1}{c}{(35)} \\
\hline
  -0.45 & 0.11 & 0.17 & 0.07 & 0.1111 & 0.0082 & -0.0623 & 3.25 & 1.094 & SOS,SOS & P22,P22,2MASS & AGIS\\
  -0.15 & 0.07 & 0.13 & 0.04 & 0.2381 & 0.0096 & -0.0613 & 2.35 & 1.071 & SOS,SOS & B15,P22,B15 & AGIS\\
  -0.13 & 0.08 & 0.24 & 0.05 & 0.1858 & 0.0084 & -0.0630 & 6.61 & 1.124 & SOS,SOS & B15,B15,G18 & AGIS\\
  -0.02 & 0.09 & 0.10 & 0.06 & 1.1215 & 0.0129 & -0.0499 & 7.58 & 1.165 & P21,DR4 & B15,B15,B15 & NSS\\
  -0.17 & 0.08 & 0.09 & 0.05 & 0.2185 & 0.0130 & -0.0650 & 11.28 & 1.260 & SOS,SOS & B15,B15,B15 & AGIS\\
\hline\end{tabular}
\tablefoot{The meaning of the different columns is as follows: (1) Literature name of the star; (2) $Gaia$ DR4 identification; (3) and (4) equatorial coordinates (J2000); (5) Original period of pulsation; (6) Fundamentalised period of pulsation (for mixed-mode DCEPs, the longest period is listed); (7) mode of pulsation -- F, 1O, F1O, and 1O2O indicate the fundamental, first overtone, and the mixed-mode pulsation modes, respectively; (8) to (23) magnitudes and errors for the $G, G_{BP}, G_{RP}, V, I, J, H, K_s$ bands, respectively; (24) to (27) iron and $\alpha$-element abundances; (28) to (32) parallax, parallax error,  parallax zero-point bias corrections (\texttt{tentative\_parallax\_correction}), \texttt{astrometric\_gof\_al} (gof) and \texttt{RUWE} values from \textit{Gaia} DR4 compiled as specified in Appendix~\ref{sect:analysisOfParallaxes}; (33) flag indicating the source of the identification of the DCEP and the adopted period of pulsation (left) and source of the $Gaia$ photometry (right). The meaning of the acronyms is P21=\citet{Piet2021}; SOS=Specific Object Studies table in $Gaia$ DR4 \citep[\it vari\_ceph][]{Ripepi2026_tech}; DR4=main $Gaia$ table {\it gaia\_source} (Gaia Collaboration, Brown et al. in preparation); 
(34) source of the $V$ (left), $I$ (middle) and $J,\,H,\,K_S$ (right) photometry: B15=\citet{Bhardwaj2015}; G18=\citet{Groenewegen2018}; P22 = magnitudes calculated on the basis of the $Gaia$ bands using the transformations to the Johnson-Cousins system by \citet{Pancino2022}; B24=\citet{Bhardwaj2024}; 2MASS=magnitudes calculated in this work based on the 2MASS survey data \citet{Skrutskie2006}; (35) the `astro\_orig' flag specifies the astrometric origin, abbreviated as AGIS (Astrometric Global Iterative Solution) or NSS (Non-single object). Only the first five lines are shown to guide the reader as regards the table content. The entire version of the table will be published at CDS (Centre de Données astronomiques de Strasbourg, https://cds.u-strasbg.fr/).}
\end{table*}

\begin{figure*}[h!]
   \vbox{ 
   \hbox{
   \includegraphics[width=9cm]{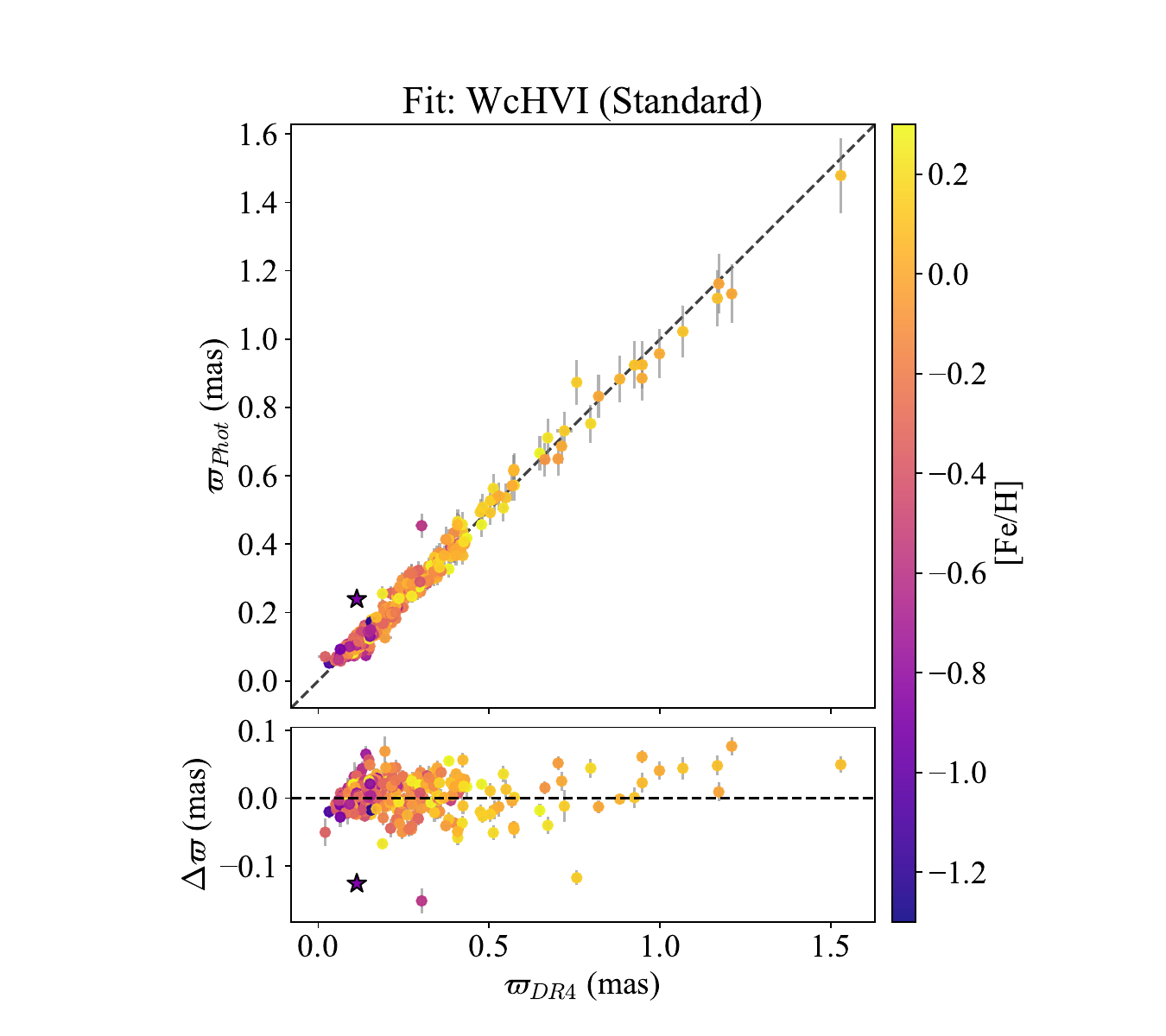}
   \includegraphics[width=9cm]{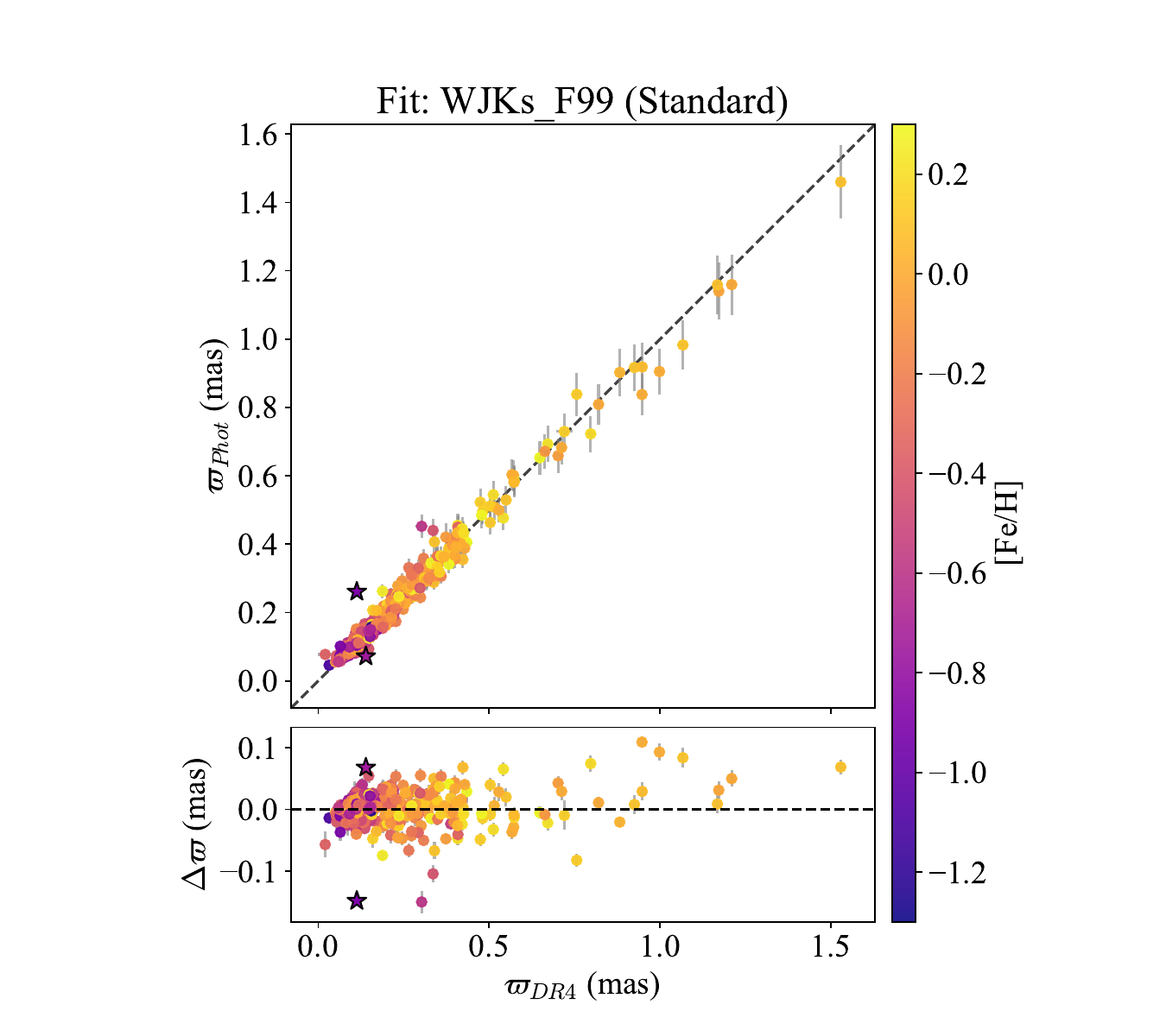}
}
\hbox{
 \includegraphics[width=9cm]{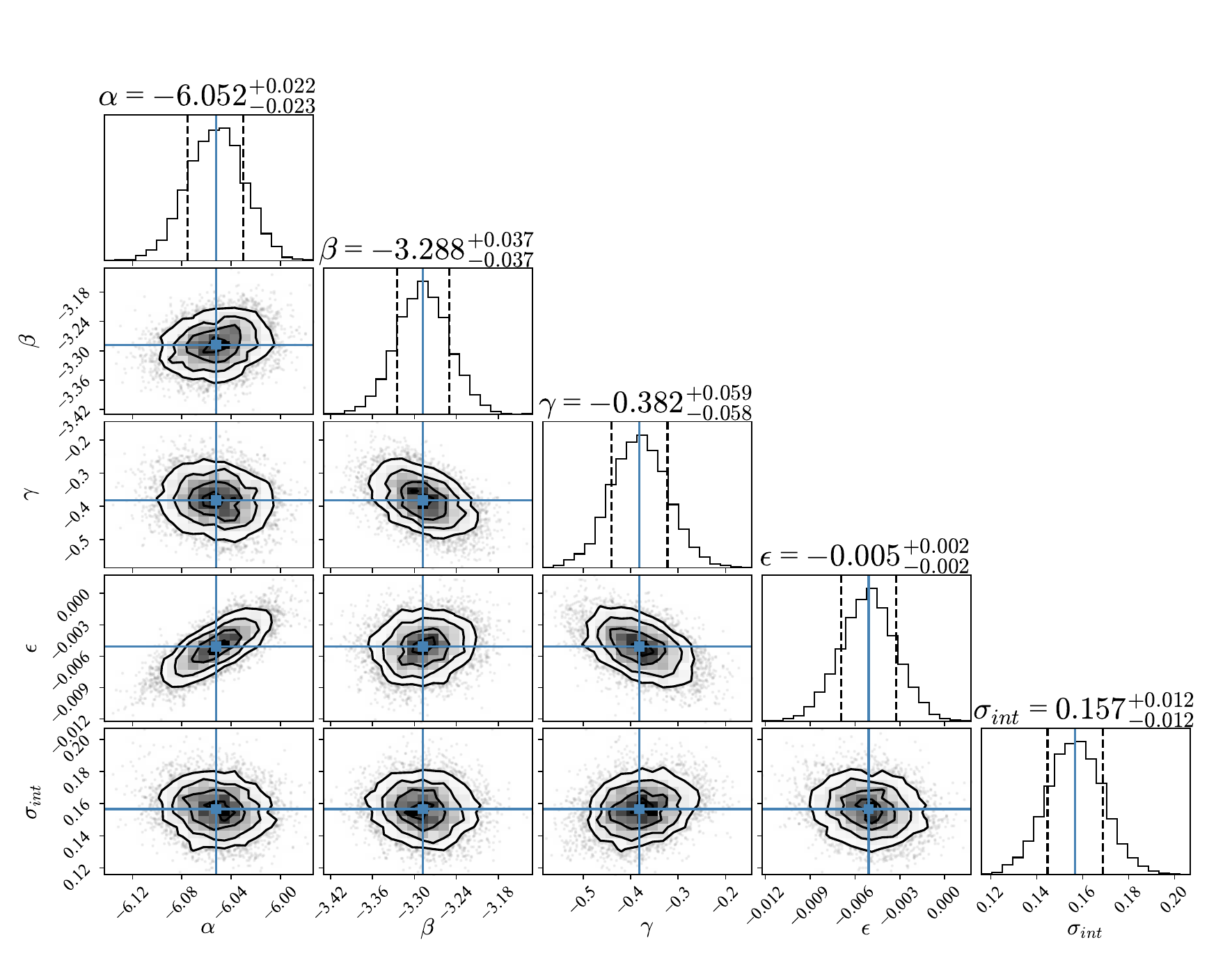}
    \includegraphics[width=9cm]{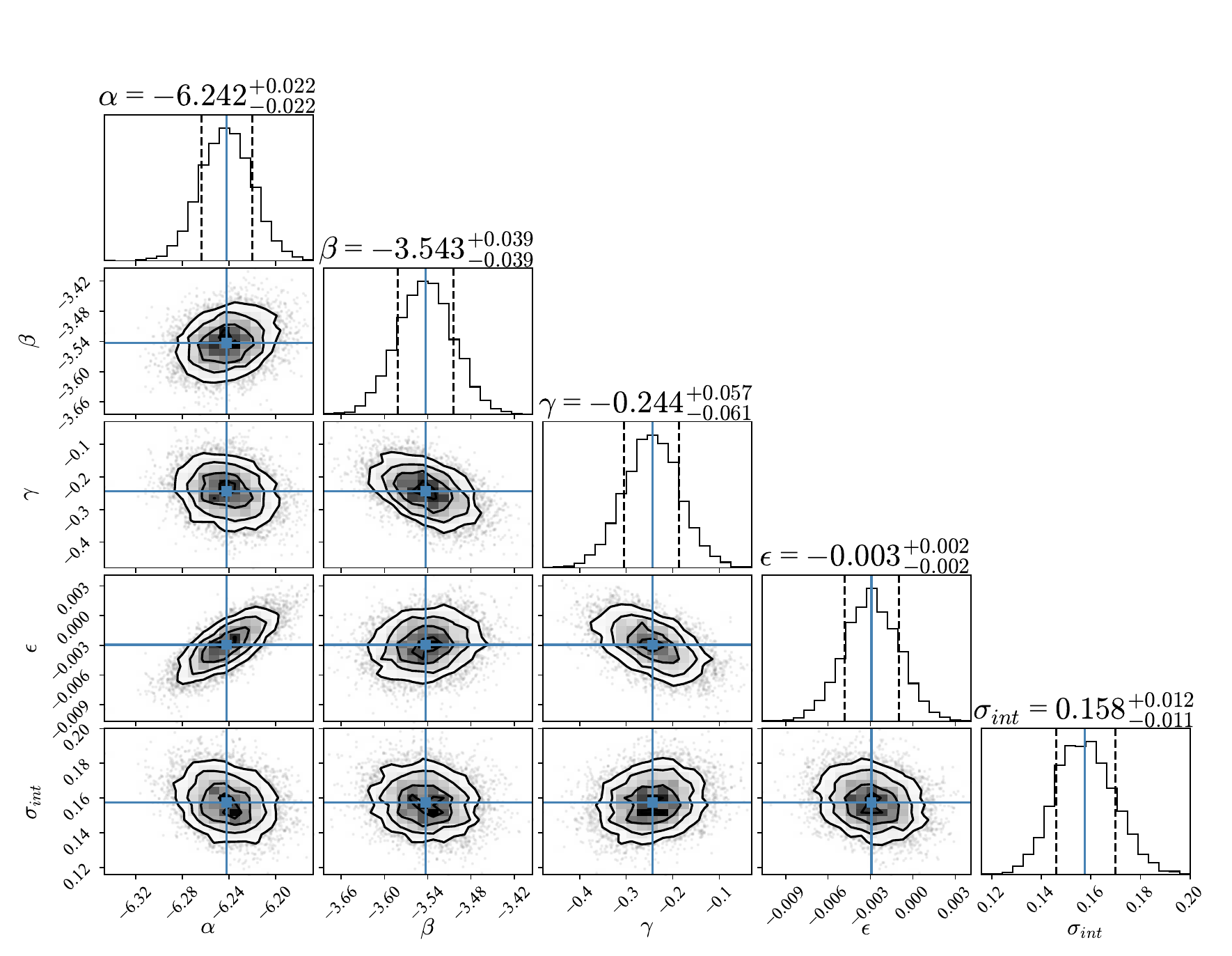}
}}   
   \caption{Top panels: examples of comparison between photometric parallax and the bias-corrected $Gaia$ DR4 one in the case of the WcHVI and WJK$_s$ (F99) Wesenheit magnitudes. In filled circles and filled stars are the objects not considered or considered as outliers by the Cauchy loss function. All the data are colour-coded according to their [Fe/H] ratio.
   Bottom panels: examples of corner plots with the posterior distributions for the output parameters and the best-fit solution obtained for the WcHVI and WJK$_s$ (F99) Wesenheit magnitudes.
   }
\label{fig:parallax_comparison}
\end{figure*}

\begin{figure*}[h!]
   \vbox{ 
   \hbox{
   \includegraphics[width=9cm]{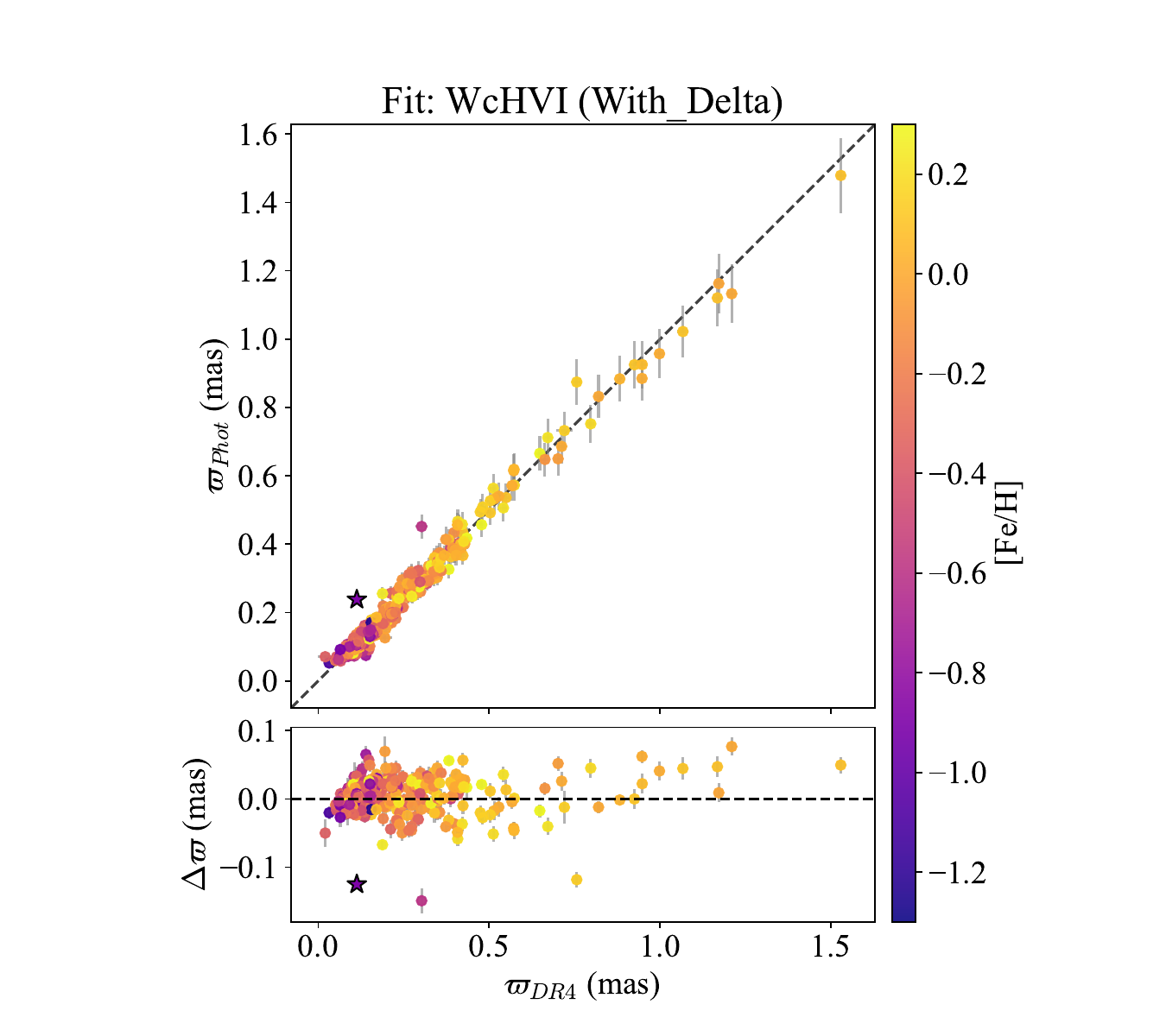}
   \includegraphics[width=9cm]{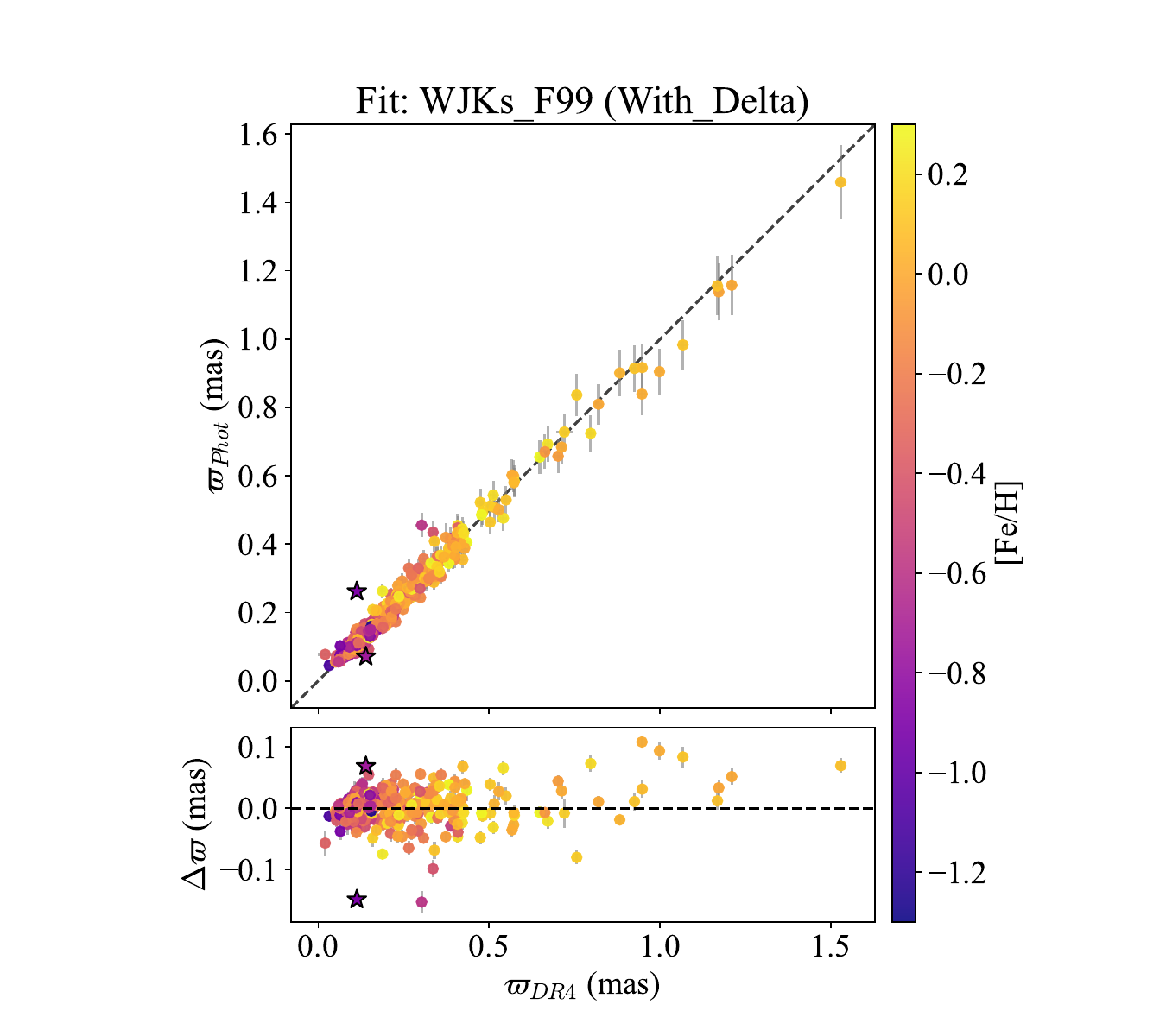}
}
\hbox{
 \includegraphics[width=9cm]{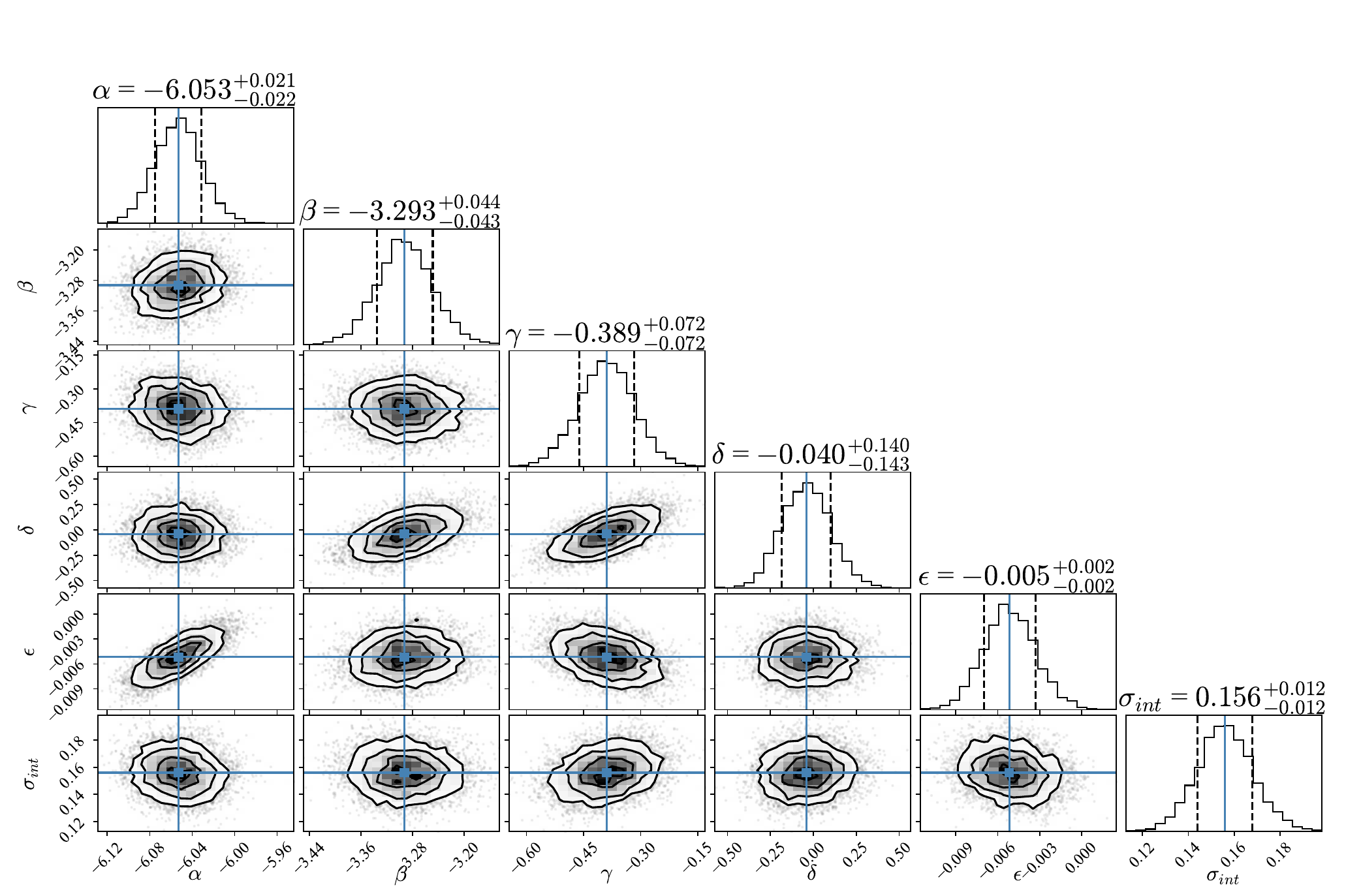}
    \includegraphics[width=9cm]{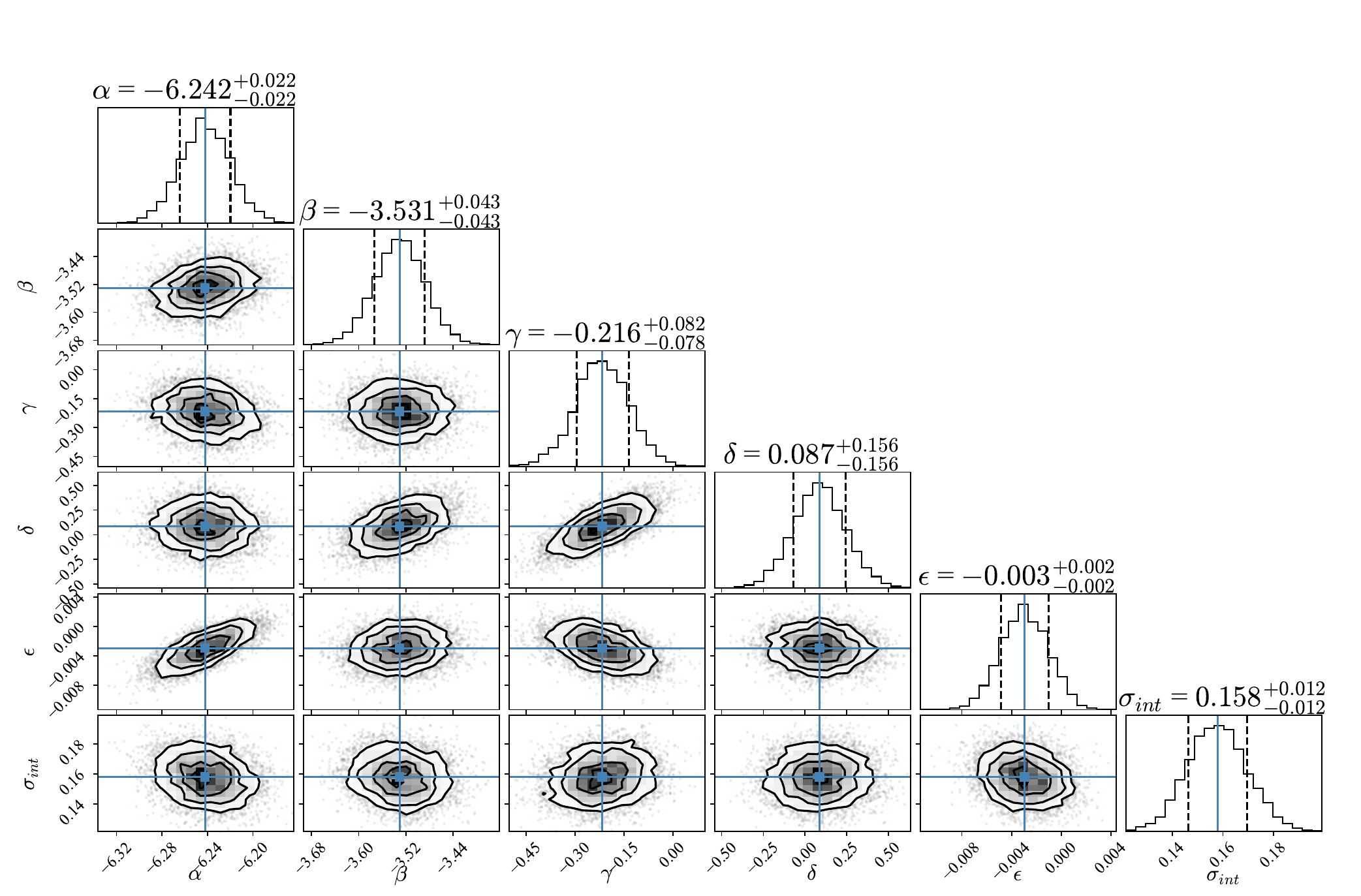}
}}   
   \caption{As in Fig.~\ref{fig:parallax_comparison} but with the $\delta$ term.   }
\label{fig:parallax_comparison_withDelta}
\end{figure*}
\newpage

\begin{figure}[h!]
   \includegraphics[width=8cm]{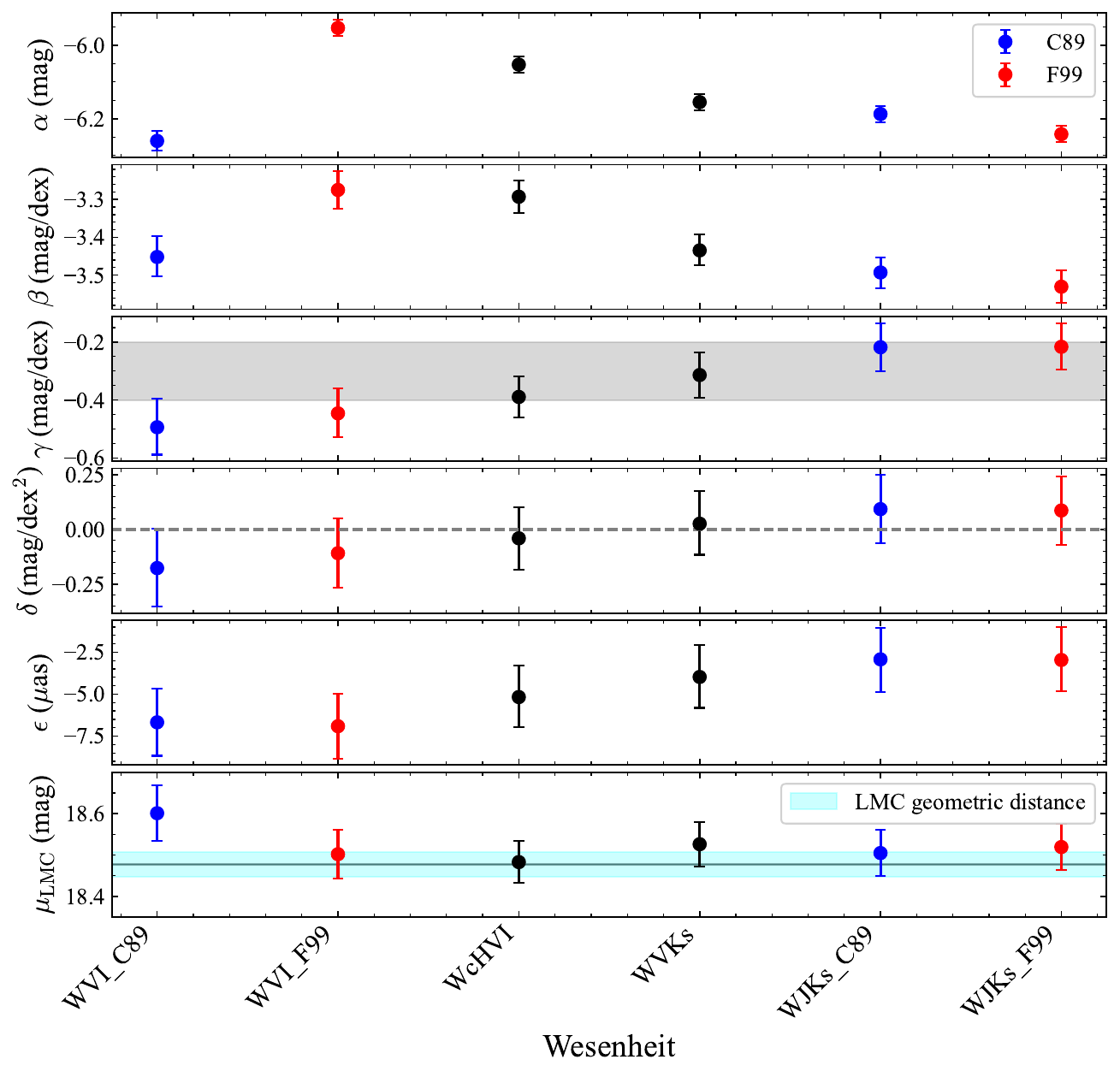}
   \caption{As in Fig.~\ref{fig:coefficientsBaseline}, but for the case with $\delta$.}
              \label{fig:coefficientsBaseline_withDelta}
   \end{figure}   


\end{appendix}

\end{document}